\documentclass[twocolumn]{aastex631}
\ifdefined\pdfoutput\pdfoutput=1\fi

\usepackage{amsmath}
\usepackage{amssymb}
\usepackage{graphicx}
\usepackage{booktabs}

\newcommand{\target}{BD+05\,4868\,Ab}
\newcommand{\um}{\,\micron}
\newcommand{\fmax}{f_{\rm max}}
\newcommand{\chisq}{\chi^{2}}

\shorttitle{Open Reanalysis of JWST MIRI/LRS Transits of BD+05 4868 Ab}
\shortauthors{Jim\'enez Alba}

\begin{document}

\title{An Independent, Open, and Offline-reproducible Archival Reanalysis of Two JWST MIRI/LRS Transits of the Disintegrating Planet BD+05\,4868\,Ab: A Repeatable Mid-infrared Dust Spectrum and a Later Red Centroid}

\correspondingauthor{David Jim\'enez Alba}
\email{djimenezalba@gmail.com}

\author[0009-0007-2264-3540]{David Jim\'enez Alba}
\affiliation{Independent Researcher, Barcelona, Spain}

\begin{abstract}
\target\ is a disintegrating rocky planet on a 1.27 day orbit, discovered by \citet{Hon2025}. JWST program GO~8739 (PI: M.~Hon) observed two consecutive transits with MIRI/LRS slitless spectroscopy on 2025 October 9--11, and the observing team has reported phase-resolved spectra, a sharp mid-infrared feature, and grain evolution along the tail at conferences \citep{Tusay2026CS23,Hon2026EXO6}. I present an independent, open, offline-reproducible quantitative reanalysis of the public data, offered as a reusable benchmark, not a first detection. After registering the one-based extraction limits to detector rows [7:395] (median residual $+0.0268$ pixel against the reference trace) and identifying host and companion as Gaia DR3 2700378125204437760 and 2700378125203895808, a two-source extraction yields depth contrasts between 11.0--11.5 and 9.0--9.25\um\ of 4407.66 and 4365.15 ppm in the two transits (joint 4386.41 ppm; scatter 106--252 ppm across noise models). The two 29-channel spectra correlate with $r=0.95416$. Absorption at 10.75--11.75\um\ has a later depth-weighted centroid than at 5.00--6.50\um\ by $26.44\pm5.86$ and $17.03\pm2.73$ minutes on a shared phase window ($17.70\pm3.69$ and $11.75\pm1.79$ minutes on a narrower one). The companion, two sky regions, and held-out out-of-transit windows show no comparable signal. Laboratory optical constants rank crystalline olivine first, but the fits are formally poor; the exact composition, lattice temperature, grain-size sequence, and any role of radiation pressure depend on detrending, covariance, and extraction choices and remain hypotheses. Code, data, and results are archived at doi:10.5281/zenodo.25259550.
\end{abstract}


\section{Introduction}

A handful of transiting objects show variable, asymmetric transits that are attributed to comet-like tails of dust escaping from small rocky planets: KIC\,12557548\,b \citep{Rappaport2012}, KOI-2700\,b \citep{Rappaport2014}, and K2-22\,b \citep{SanchisOjeda2015}. In the standard picture a low-mass planet with a molten dayside loses mass in a thermally driven wind in which refractory grains condense \citep{PerezBecker2013,Booth2023}; the field is reviewed by \citet{vanLieshout2018}. The transit profiles constrain the grains through forward scattering and tail morphology \citep{Brogi2012,Budaj2013,vanLieshout2014,vanLieshout2016}, and the wavelength dependence of the transit depth constrains grain sizes \citep{Croll2014,Bochinski2015}. Because the dust is thought to sample the interior of the planet, mid-infrared spectroscopy of the tails was predicted to identify mineral species through their vibrational bands \citep{Bodman2018,Okuya2020}. The first such observation, of K2-22\,b with the JWST Mid-Infrared Instrument, disfavored iron-dominated core material and was consistent with magnesium silicates, but was limited by signal-to-noise ratio \citep{Tusay2025}.

\target\ changed the observational prospects. \citet{Hon2025} discovered it in TESS photometry of a bright ($V=10.16$) K dwarf: the 1.27 day transits are 0.8\%--2.0\% deep, variable, and asymmetric, with prominent dust tails in both the leading and trailing directions. From the transit profile and an analytic model of grain drift they inferred large grains ($\sim$1--10\um), a mass-loss rate of about $10\,M_\oplus\,{\rm Gyr}^{-1}$, and a roughly lunar-mass body; the host has an M-dwarf companion at a projected separation of 130~au. Later work placed a $5\sigma$ upper limit of $4.8\,M_\oplus$ on the planet mass and searched for escaping gas \citep{Oberg2026,Walker2026}, and measured a sky-projected obliquity consistent with alignment \citep{Oberg2026,Giacalone2026}.

JWST program GO~8739 (PI: M.~Hon; co-PI: N.~Tusay; ``Precise Direct Interior Composition Measurements of a New Disintegrating Terrestrial Planet'') observed the system with the MIRI low-resolution spectrometer in 2025 October. The observing team has already presented its results in public. \citet{Tusay2026CS23} described the phase curve, the two transits, and a comparison with dust extinction models at Cool Stars~23 on 2026 June 18, as preliminary results. (N.~Tusay's public curriculum vitae also lists preliminary results presented at the AAS topical conference AASTCS~11 in Denver in 2026 March; I have not located an abstract and therefore do not cite it formally.) \citet{Hon2026EXO6} reported, at Exoplanets~6 on 2026 July 1, phase-resolved transmission spectra along the dust tail, an unusually sharp mid-infrared feature that is difficult to reproduce with standard mixtures of silicate grains, and inferred grain sizes and compositions that evolve along the tail. These presentations predate the public release of the data on 2026 October 11. They establish the team's priority for the spectroscopy, the mid-infrared feature, and the qualitative evolution of the grains. Nothing in this paper is a claim to a first detection of any of these.

What this paper adds is a complete, publicly archived, byte-reproducible numerical benchmark built only from public archive products. It consists of (i) an explicit registration of the extraction coordinates, (ii) the Gaia identification of the host and its companion, (iii) a two-transit spectrum with three different uncertainty conventions and nine alternative reductions, (iv) a chromatic timing measurement on phase windows shared by both transits, (v) controls on the companion star, on sky regions, and on held-out out-of-transit data, and (vi) a mineralogical comparison in which the degeneracies are reported next to the preferred model. To my knowledge it is the first such benchmark for this data set to be archived in public; I make no claim that these quantities have not been computed elsewhere, and in particular the observing team's own analysis is not public in numerical form.

The analysis is retrospective. The two event windows, the informative bands, and the promising mineral family were known before the final reduction was frozen, and no third transit exists that could have been reserved. The measurements are therefore reported with explicit sensitivities, and the physical interpretation is kept conditional throughout.

Section~\ref{sec:obs} describes the data, the coordinate registration, and the reduction. Section~\ref{sec:spec} presents the two-transit spectrum and the mineralogical comparison. Section~\ref{sec:timing} treats the chromatic timing and the phase-resolved spectra. Section~\ref{sec:controls} collects the controls and null tests. Section~\ref{sec:disc} discusses what is and is not established and lists falsifiable predictions, and Section~\ref{sec:summary} summarizes the results and the archive.

\section{Observations, Registration, and Reduction} \label{sec:obs}

\subsection{Archival data}

I use only public products of JWST \citep{Gardner2023} program GO~8739 retrieved from the Mikulski Archive for Space Telescopes (MAST). The data were taken with the Mid-Infrared Instrument \citep[MIRI;][]{Rieke2015,Wright2023} and its low-resolution spectrometer \citep[LRS;][]{Kendrew2015} in the slitless time-series mode \citep{Bouwman2023}. The single visit consists of five consecutive exposures of 9770 integrations each (48,850 integrations) in the SLITLESSPRISM subarray ($72\times416$ pixels) with the FASTR1 readout pattern, 16 groups per integration, an effective integration time of 2.704~s, and a cadence of 2.70355~s. The first and last integration midpoints are 2025 October 9 11:49:16.56 UTC and 2025 October 11 00:34:40.01 UTC (${\rm BJD_{TDB}}$ 2460957.997257 and 2460959.528672). The visit spans 36.75~hr, or 1.20 orbital periods of 30.52~hr, and was placed to contain two transits and the orbital phase of secondary eclipse between them. The products were generated by the standard calibration pipeline, version 3.0.0 \citep{Bushouse2026}, with reference context \texttt{jwst\_1584.pmap}. The science association became public on 2026 October 11.

Each exposure is delivered in eight segments, so the archive holds 40 count-rate (RATE) images, each averaging about 55 minutes of data. I number the segments from 0 to 39 in time order. All segment, row, column, and channel indices in this paper are zero-based; FITS keywords keep their native convention. The analysis uses (i) the 40 RATE images, (ii) the five RATE images of the dedicated background observation of the same program, (iii) the 40 files of per-integration extracted spectra (X1DINTS), and (iv) the pipeline white-light table, which supplies barycentric times. Both time columns were checked sample by sample against the integration time tables.

\subsection{Source identification}

The host is Gaia DR3 2700378125204437760 (TIC~466376085; $G=9.84$, parallax 22.93~mas) and its companion is Gaia DR3 2700378125203895808 ($G=12.77$, parallax 23.16~mas) \citep{Gaia2016,Gaia2023}. I refer to them as A and B. Their separation is $3\farcs019$ at the Gaia reference epoch and $3\farcs099$ at the epoch of the visit after linear propagation of the proper motions, and the propagated position of A agrees with the target position in the file headers to better than 1~mas. On the detector the two traces lie at columns 35.53 (A) and 46.11 (B) in row 185, where the wavelength of A is 11.21\um, a separation of 10.58 columns. B is also displaced along the dispersion axis, so a given detector row samples different wavelengths in the two stars. In the rows that define the channels of A, the out-of-transit flux ratio B/A rises from 0.141 at 5.125\um\ to 0.226 at 12.475\um. The companion is therefore both a contaminant that must be modeled and a simultaneous on-detector control (Section~\ref{sec:bsky}).

\subsection{Registration of the extraction coordinates}

The X1DINTS headers give the limits of the pipeline extraction region as ${\tt EXTRYSTR}=8$ and ${\tt EXTRYSTP}=395$. These keywords are one-based and inclusive: version 3.0.0 of the pipeline extraction code writes the start as the zero-based limit plus one. The 388 wavelength samples of each extracted spectrum therefore belong to zero-based detector rows 7 through 394, that is, to the Python slice \texttt{[7:395]}. I verified the assignment against the independent spectral reference solution for the slitless LRS (reference file \texttt{jwst\_miri\_specwcs\_0015.fits}). With the map \texttt{[7:395]} the median offset between the two row--wavelength relations is $+0.0268$ pixel; reading the keywords as zero-based shifts every wavelength by one row and gives $-0.9732$ pixel. The error is not negligible for a spectrum with an edge as steep as the one found here: with the one-row-shifted map the correlation between the two transit spectra defined in Section~\ref{sec:spectrum} is 0.9486 instead of 0.9542. All measurements below use the corrected map, and the shifted one is kept in the archive only as a regression diagnostic.

\subsection{Two-source extraction from the rate images}

The primary reduction starts from the RATE images and fits both stars. Pixels flagged as unusable in the data-quality array are rejected; no pixel in the fitting region is flagged as saturated. The per-pixel median of the five dedicated background images is subtracted from every science image. The background has a mean level of 38--39~DN~s$^{-1}$ on both sides of the traces and under trace A (Figure~\ref{fig:controls}a). Trace positions are measured on the median reference frame by fitting two Gaussians of common width plus a constant, and the centroids are regressed against detector row over rows 140--387. For each row an empirical cross-dispersion profile is then built by reflecting the wing of A that faces away from B, after a linear sky subtraction, and median-smoothing over seven rows. Finally, in every row of every image, two copies of this profile (one for each star), a constant, and a spatial slope are fitted simultaneously to the usable pixels of columns 18--68. The amplitude of the A profile is the flux of the host in that row.

Spectra are formed by summing rows over 27 half-open channels of width 0.25\um\ from 5.00 to 11.75\um\ and two broader channels, $[11.75, 12.30)$ and $[12.30, 12.65)$\um, 29 channels in all. Channels are named by their central wavelengths (5.125, 5.375, \ldots, 11.625, 12.025, and 12.475\um).

\subsection{Light curves, depths, and alternative reductions} \label{sec:depths}

For each channel $k$ the 40 segment fluxes $F_k$ are normalized by the median of the reference segments and a smooth trend is fitted,
\begin{equation}
B_k(h) = c_{0} + c_{1}\,(h-20) + A\,e^{-h/\tau},
\end{equation}
where $h$ is the time in hours and $\tau$ is restricted to 0.2--25~hr. The trend is fitted to segment 0 and to segments 10--32. Segments 10--32 are the out-of-transit reference; they cover orbital phases $+0.157$ through $0.5$ to $-0.180$. Segment 0 (phase $-0.144$) anchors the exponential settling ramp that is characteristic of MIRI time series \citep{Bouwman2023}. The depth in parts per million is
\begin{equation}
D_k = 10^{6}\left[1 - \frac{F_k}{B_k}\right].
\end{equation}
Two limitations of this baseline should be kept in mind. Segment 0 may already contain absorption by the leading tail, and the reference interval may contain faint wings of the tails or structure at secondary eclipse. Either would bias the trend. Depths are therefore always reported together with alternative baselines.

Orbital phase is computed from the epoch of minimum light and the period of \citet{Hon2025}, ${\rm BJD_{TDB}}$ 2460556.2892 and 1.271869~days, and wrapped to $[-0.5, 0.5)$. The dynamical conjunction modeled by \citet{Oberg2026}, ${\rm BJD_{TDB}}$ 2460556.2584, is 44.35 minutes earlier. Phases in this paper are labels on the minimum-light clock and not measurements of conjunction.

The core spectrum of the first transit (T1) is the mean of segments 4 and 5 (phases $-0.024$ and $+0.006$), and that of the second transit (T2) is the mean of segments 37 and 38 (phases $-0.030$ and $0.000$). The joint spectrum weights the two transits equally. The headline statistic is the contrast
\begin{equation} \label{eq:contrast}
C \equiv \tfrac{1}{2}\left[D(11.125\um) + D(11.375\um)\right] - D(9.125\um),
\end{equation}
the difference between the mean depth at 11.0--11.5\um\ and the depth at 9.0--9.25\um.

I report three uncertainty conventions, because they answer different questions. The \emph{internal scatter} is the standard deviation of the same statistic over the 23 reference segments, with four degrees of freedom removed for the trend, divided by the square root of the number of segments averaged. The \emph{adjacent-pair} estimate replaces single segments by the 11 non-overlapping pairs of adjacent reference segments and so includes the correlation between neighbors. The \emph{block-refit} estimate draws circular blocks of complete reference residual spectra, applies them to the trend, refits the trend in every channel, and restores the measured signal on the in-event segments; it is run for block lengths of 1, 2, 4, and 6 segments. The residuals are correlated in time: the lag-one autocorrelation of the reference residuals has a median of 0.30 over the channels and reaches 0.64.

To expose the dependence on analysis choices, the whole chain is repeated for eight alternatives to the primary reduction: a fitting window widened to columns 12--68; Gaussian instead of empirical profiles; box apertures of half-width 3 and 4 pixels; a linear and a quadratic trend, both fitted to segments 10--32 only; local linear baselines that use only the reference segments nearest to each transit; and the ratio of A to B in the same detector rows. The last is a deliberately severe test, since it divides by a star that is four to seven times fainter and is observed at different wavelengths in the same rows.

\subsection{The pipeline spectra as an independent product} \label{sec:x1d}

The pipeline X1DINTS spectra provide a second route to the light curves, at the cadence of single integrations. They are extracted from columns 30--41 with sky strips at columns 10--17 and 54--61 (Figure~\ref{fig:controls}a); the dedicated background step was skipped in the archive processing. I keep detector rows that are usable in more than 97\% of the integrations of a segment (286 rows fall in the analyzed band), enforce identical channel membership throughout, divide each row by its median, and reject excursions beyond eight scaled median absolute deviations. Medians over ten contiguous subdivisions of each segment give 400 samples at a cadence of about 5.5 minutes, and twenty subdivisions give 800 samples at 2.7 minutes. The same trend family is fitted, with the first 0.3~hr of the visit trimmed. One missing flux sample is left missing; no value is substituted.

The two products agree on the shape of the spectrum but not on its amplitude in the red. The X1DINTS contrast is 5106 ppm with the default trend (5320 ppm without trimming, 5855 ppm with a linear trend, 5248 ppm with a quadratic trend, and 5031 ppm at the finer cadence), compared with 4386 ppm from the two-source fit. For segment 4 relative to segment 10, the X1DINTS depth minus the two-source depth is within 314 ppm in every channel below 10\um, but grows to $+1835$ ppm at 11.125\um, $+2012$ ppm at 11.375\um, and $+6142$ ppm at 12.475\um. The products differ in aperture, in the estimate of the sky, and in the treatment of the companion, whose relative flux increases toward the red. I do not assign a unique cause. The amplitude of the red part of the spectrum, and with it the absolute value of $C$, must be regarded as sensitive to the extraction at the level of several hundred ppm.

\section{Two-Transit Transmission Spectrum and Mineralogical Modeling} \label{sec:spec}

\subsection{The spectrum and its repeatability} \label{sec:spectrum}

Figure~\ref{fig:spectrum}a shows the core spectra of the two transits, and Table~\ref{tab:spectrum} in the Appendix lists them. The depth declines from 4182 ppm (T1) and 3460 ppm (T2) in the bluest channel to a minimum near 9.1--9.4\um, rises steeply to a maximum at 11.1--11.4\um, and falls again toward 12.5\um. In the joint spectrum the minimum is 1191 ppm at 9.375\um\ and the maximum is 5653 ppm at 11.125\um. The second transit is shallower throughout: its mean depth over the 29 channels is 0.80 times that of the first.

The contrasts of Equation~(\ref{eq:contrast}) are
\begin{equation}
C_{\rm T1} = 4407.66\ {\rm ppm}, \qquad C_{\rm T2} = 4365.15\ {\rm ppm},
\end{equation}
and the joint value is $C = 4386.41$ ppm. The internal scatter of the joint contrast is 105.97 ppm and the adjacent-pair estimate is 122.49 ppm. The block-refit simulations give a standard deviation of 251.71 ppm for blocks of four segments, with a central 95\% range of 3991--4962 ppm, and between 240 and 261 ppm for the other block lengths. The contrast thus exceeds the largest of these estimates by a factor of 17. The two halves of the red side behave alike: against the 9.125\um\ channel, the 11.125\um\ channel gives 4593 and 4229 ppm in T1 and T2, and the 11.375\um\ channel gives 4222 and 4502 ppm.

The near equality of $C_{\rm T1}$ and $C_{\rm T2}$, to 1\%, is closer than either the uncertainty or the 20\% difference in overall depth would lead one to expect, and it is not reproduced by the alternative reductions (Table~\ref{tab:reductions}), in which the two contrasts differ by up to 1717 ppm. It should not be read as a measurement of repeatability at the 1\% level.

The shapes of the two spectra are similar. The Pearson correlation of the two 29-channel core spectra is $r = 0.95416$ (0.95411 with the independent batched solver used for the held-out tests of Section~\ref{sec:heldout}). Scaling T1 by a single factor of 0.817 to match T2 leaves $\chisq = 99.76$ for 28 nominal degrees of freedom under the internal single-transit variances. The shapes therefore differ in detail by more than the internal scatter, as might be expected for a variable dust cloud, and the two measurements share the instrument, the trend estimate, and the noise model. I describe the spectrum as repeatable in the sense that its main structure, namely the declining blue continuum, the minimum near 9.2\um, the steep edge, and the peak near 11.2\um, recurs in both transits.

\subsection{Dependence on the reduction}

Table~\ref{tab:reductions} and Figure~\ref{fig:controls}b give the contrast, the two-transit correlation, and the timing lags of Section~\ref{sec:timing} for the nine reductions. The joint contrast ranges from 4157 to 5670 ppm. Seven reductions that share a global trend give $r$ between 0.907 and 0.956. Local baselines lower the correlation to 0.63, and the same-row A/B ratio destroys it ($r=-0.20$) while increasing the uncertainty of $C$ fourfold. The feature itself is present in every reduction, but its amplitude is uncertain by considerably more than the internal scatter of any single reduction, and the claim of a repeatable spectral shape depends on modeling the companion instead of dividing by it.

\begin{table*}[t!]
\centering
\caption{The spectral contrast, the two-transit correlation, and the red-minus-blue centroid lag for nine reductions and three controls} \label{tab:reductions}
\footnotesize
\begin{tabular}{lrrrrrrrr}
\toprule
 & \multicolumn{3}{c}{Contrast $C$ (ppm)} & & \multicolumn{2}{c}{Wide-window lag} & \multicolumn{2}{c}{Narrow-window lag} \\
\cmidrule(lr){2-4}\cmidrule(lr){6-7}\cmidrule(lr){8-9}
Reduction or control & T1 & T2 & Joint & $r$ & T1 & T2 & T1 & T2 \\
\midrule
Primary reduction & 4407.7 & 4365.2 & $4386.4 \pm 106.0$ & $+0.9542$ & 26.44 & 17.03 & 17.70 & 11.75 \\
Fit window, columns 12--68 & 4598.8 & 4481.0 & $4539.9 \pm 103.0$ & $+0.9487$ & 28.57 & 16.68 & 19.17 & 11.52 \\
Gaussian spatial profiles & 4430.1 & 4428.4 & $4429.3 \pm 107.1$ & $+0.9564$ & 26.23 & 16.90 & 17.63 & 11.67 \\
Box aperture, half-width 3 pixels & 5251.1 & 3986.1 & $4618.6 \pm 115.6$ & $+0.9542$ & 24.49 & 17.10 & 16.51 & 11.59 \\
Box aperture, half-width 4 pixels & 5461.2 & 4084.6 & $4772.9 \pm 143.3$ & $+0.9074$ & 22.82 & 17.52 & 15.38 & 11.83 \\
Linear trend & 5618.4 & 4751.7 & $5185.1 \pm 124.2$ & $+0.9156$ & 16.07 & 16.96 & 11.31 & 11.75 \\
Quadratic trend & 4929.8 & 4062.5 & $4496.2 \pm 110.2$ & $+0.9274$ & 17.75 & 19.14 & 12.40 & 13.05 \\
Local linear baselines & 3553.9 & 4760.0 & $4157.0 \pm 131.0$ & $+0.6256$ & 38.80 & 19.56 & 25.57 & 13.39 \\
Same-row A/B ratio & 6528.2 & 4811.1 & $5669.6 \pm 453.1$ & $-0.1985$ & 6.55 & 14.89 & 5.28 & 9.86 \\
\midrule
Companion B & $-1178.7$ & $-396.8$ & $-787.7 \pm 408.6$ & \nodata & \nodata & \nodata & \nodata & \nodata \\
Left sky (columns 18--25) & $-174.6$ & $-442.7$ & $-308.6 \pm 81.4$ & \nodata & \nodata & \nodata & \nodata & \nodata \\
Right sky (columns 58--66) & $-112.8$ & $-41.7$ & $-77.2 \pm 91.0$ & \nodata & \nodata & \nodata & \nodata & \nodata \\
\bottomrule
\end{tabular}
\par\vspace{4pt}
\parbox{0.96\textwidth}{\footnotesize \textsc{Note}---$C$ is defined in Equation~(\ref{eq:contrast}); the uncertainty of the joint value is the internal scatter of each reduction. $r$ is the Pearson correlation of the T1 and T2 core spectra over 29 channels. Lags, in minutes, are red (10.75--11.75\um) minus blue (5.00--6.50\um) depth-weighted centroids on the wide ($[-0.0989, +0.0448]$) and narrow ($[-0.0840, +0.0298]$) phase windows. The controls are extracted from the same detector rows as the host and are expressed in units of the host flux.}
\end{table*}

\subsection{Dust model and fit statistic} \label{sec:model}

The mineralogical comparison is deliberately simple and fully specified. For each material I compute extinction per unit solid volume with Mie theory for homogeneous spheres and for spheres with a vacuum core \citep{BohrenHuffman1983}, averaged in the manner of a distribution of hollow spheres \citep{Min2005}: five equally weighted vacuum fractions from zero to a maximum $\fmax$ of 0.6 or 0.8, with the outer radius chosen to conserve the solid volume. Anisotropic crystals are averaged with equal weights over their axes. The extinction is averaged over a mass-weighted lognormal distribution of logarithmic width 0.35 centered on each of 26 logarithmically spaced solid radii from 0.08 to 50\um. Models are sampled every 0.025\um\ from 4.4 to 13.3\um, convolved with a Gaussian line-spread function of full width $\lambda/R$, with $R$ piecewise linear through 40, 100, and 160 at 5, 7.5, and 10\um\ and constant beyond, and averaged over the detector rows of each channel with the stellar count rates as weights.

The library contains 16 materials (Table~\ref{tab:minerals}): San Carlos olivine, ${\rm Mg_{1.72}Fe_{0.21}SiO_4}$, measured at 300, 551, 738, and 928~K \citep{Zeidler2015}; a second iron-poor olivine, ${\rm Mg_{1.9}Fe_{0.1}SiO_4}$, and fayalite \citep{Fabian2001}; forsterite \citep{Suto2006}; silicon carbide \citep{LaorDraine1993}; periclase \citep{KitzmannHeng2018}; corundum, spinel, and quartz at 928~K \citep{Zeidler2013}; ortho-enstatite at 928~K \citep{Zeidler2015}; amorphous olivine and pyroxene glasses \citep{Dorschner1995}; and metallic iron \citep{HenningStognienko1996}. The tabulated constants were taken from public compilations: the ARIA archive at the University of Oxford, the Jena database \citep{Henning1999,Jaeger2003}, and the collections distributed with OpTool \citep{Dominik2021} and by \citet{KitzmannHeng2018}. The San Carlos data are joined to a measurement of a different iron-poor olivine \citep{Zeidler2011} at 6.7\um\ to cover the short wavelengths. I refer to the four San Carlos data sets by their laboratory temperatures.

The baseline model is optically thin and has two populations of one material,
\begin{equation}
D_k = w_1\,\bar\kappa_k(a_1) + w_2\,\bar\kappa_k(a_2), \qquad w_1, w_2 \ge 0,
\end{equation}
where $\bar\kappa_k(a)$ is the channel-averaged extinction of the size distribution centered on radius $a$. All 238 allowed pairs of radii are searched. With two radii and two amplitudes the fit has 25 nominal degrees of freedom. The statistic is
\begin{equation}
\chisq = {\bf r}^{\rm T}\,{\bf \Sigma}^{-1}\,{\bf r},
\end{equation}
where ${\bf r}$ is the residual vector over the 29 channels and ${\bf \Sigma}$ is a Ledoit--Wolf shrinkage covariance \citep{LedoitWolf2004} estimated from the 23 reference residual spectra, scaled for the degrees of freedom removed by the trend and for the number of segments averaged. The shrinkage intensity is 0.26. Because 23 samples cannot determine a $29\times29$ covariance, $\chisq$ is a descriptive loss and not a calibrated likelihood. I therefore quote no goodness-of-fit probabilities, and I repeat the ranking with a covariance built from adjacent pairs and with diagonal errors.

\subsection{Ranking of the library} \label{sec:ranking}

\begin{figure*}
\centering
\includegraphics[width=\textwidth]{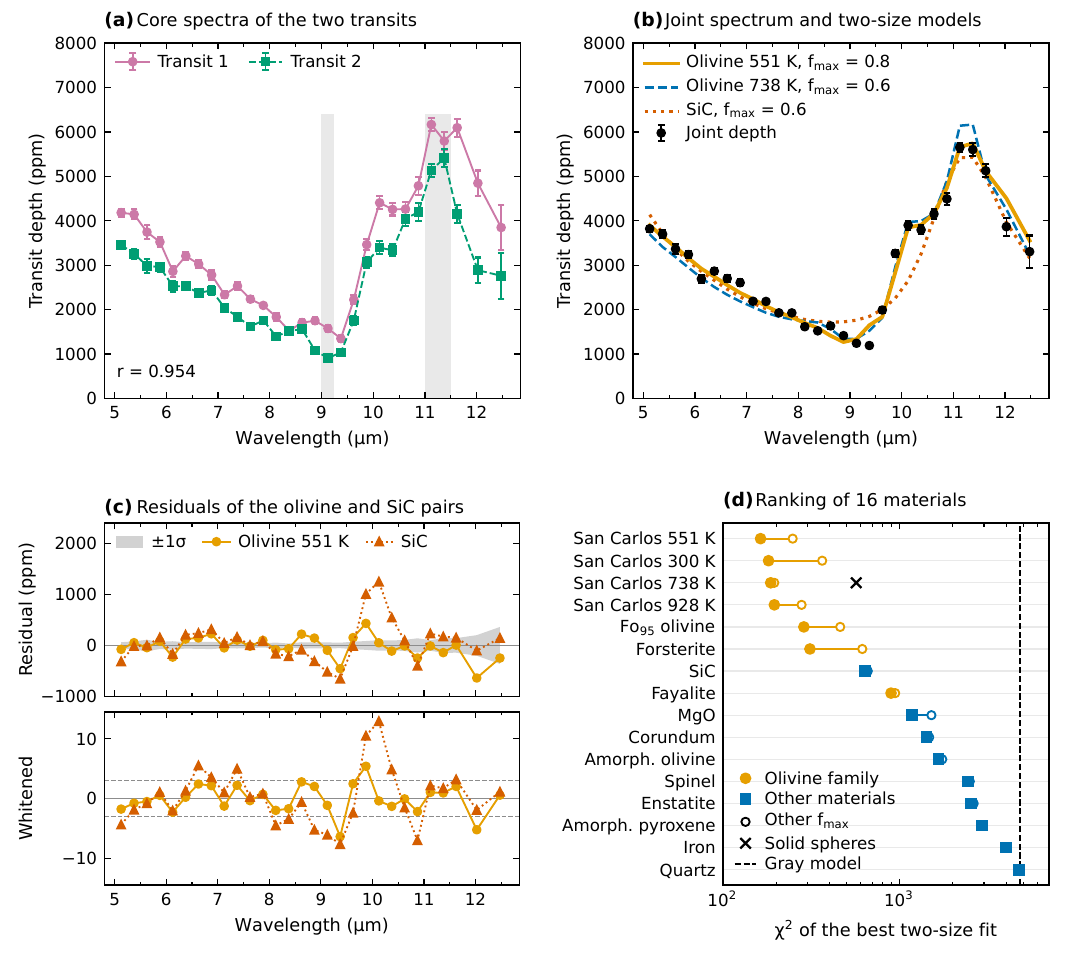}
\caption{The two-transit spectrum and its mineralogical comparison. (a) Core spectra of the first (segments 4--5) and second (segments 37--38) transit with internal single-transit uncertainties; the gray bands mark the channels that enter the contrast $C$ of Equation~(\ref{eq:contrast}). (b) Joint spectrum with the best two-size models of San Carlos olivine at 551~K ($\fmax=0.8$) and 738~K ($\fmax=0.6$) and of silicon carbide. (c) Residuals of the 551~K olivine and silicon carbide models in ppm (top; the gray band is the diagonal $\pm1\sigma$ uncertainty) and after symmetric whitening with the shrinkage covariance (bottom; dashed lines at $\pm3$). (d) $\chisq$ of the best two-size fit of each of the 16 materials; filled symbols show the better and open symbols the other value of $\fmax$, the cross is the solid-sphere model, and the dashed line is the gray model. \label{fig:spectrum}}
\end{figure*}

Table~\ref{tab:minerals}(a) and Figure~\ref{fig:spectrum}d give the ranking for the primary reduction. The San Carlos olivine at 551~K with $\fmax=0.8$ is first, with $\chisq=163.1$ and radii of 1.76 and 29.9\um. The four San Carlos temperatures lie between 163 and 195. The other two magnesium-rich olivines follow at 287 and 310, silicon carbide at 634, and fayalite at 893. Every other material is at 1176 or above, and a gray model and the best power law in wavelength give 4801 and 4506. Within this library and model family the data therefore prefer magnesium-rich crystalline olivine by a wide margin over amorphous silicates, pyroxenes, oxides, and iron.

The preference comes with three qualifications. First, no model is formally acceptable: the best pair has $\chisq=163$ for 25 nominal degrees of freedom and a largest whitened residual of 6.4. Figure~\ref{fig:spectrum}c shows where it fails. The observed edge between 9.4 and 10\um\ is steeper than the model, which lies 457 ppm above the data at 9.375\um\ and 433 ppm below them at 9.875\um, and the model is 639 ppm too deep at 12.025\um. \citet{Hon2026EXO6} reported an unusually sharp feature that standard silicate mixtures do not reproduce. The residuals found here may be related, but the team's spectra are not public and I cannot establish that the two statements describe the same structure. Second, grain shape matters as much as mineral identity: for the 738~K data, solid spheres give $\chisq=567$ where hollow spheres give 186, a larger change than that between any two of the four olivine samples. Third, the ranking is conditional on a library of 16 materials and on a two-size, optically thin model.

\begin{table*}[p]
\centering
\caption{Mineralogical comparison for the joint spectrum: library ranking, sensitivity of the preferred model, and mixtures with out-of-sample prediction} \label{tab:minerals}
\footnotesize
\renewcommand{\arraystretch}{0.83}
\begin{tabular}{llrrr}
\multicolumn{5}{l}{\textbf{(a) Best two-size fit of each material, primary reduction (25 nominal degrees of freedom)}} \\
\toprule
Material & Optical constants & $\chisq$, $\fmax=0.6$ & $\chisq$, $\fmax=0.8$ & Radii (\micron) \\
\midrule
San Carlos olivine, 551 K & \citet{Zeidler2015} & 247.9 & \textbf{163.1} & 1.76, 29.9 \\
San Carlos olivine, 300 K & \citet{Zeidler2015} & 364.1 & \textbf{181.0} & 1.76, 29.9 \\
San Carlos olivine, 738 K & \citet{Zeidler2015} & \textbf{186.1} & 195.0 & 1.36, 17.8 \\
San Carlos olivine, 928 K & \citet{Zeidler2015} & \textbf{195.2} & 278.4 & 1.36, 50.0 \\
Olivine Mg$_{1.9}$Fe$_{0.1}$SiO$_4$ & \citet{Fabian2001} & 460.5 & \textbf{286.8} & 1.76, 29.9 \\
Forsterite & \citet{Suto2006} & 614.1 & \textbf{310.4} & 1.76, 29.9 \\
Silicon carbide & \citet{LaorDraine1993} & \textbf{634.2} & 659.2 & 0.63, 50.0 \\
Fayalite & \citet{Fabian2001} & \textbf{892.8} & 942.5 & 1.05, 50.0 \\
Periclase (MgO) & \citet{KitzmannHeng2018} & \textbf{1175.7} & 1511.8 & 0.17, 29.9 \\
Corundum, 928 K & \citet{Zeidler2013} & 1468.8 & \textbf{1420.2} & 0.63, 29.9 \\
Amorphous olivine (MgFeSiO$_4$) & \citet{Dorschner1995} & 1740.7 & \textbf{1656.6} & 1.36, 6.4 \\
Spinel, 928 K & \citet{Zeidler2013} & 2492.4 & \textbf{2435.8} & 0.49, 4.9 \\
Ortho-enstatite, 928 K & \citet{Zeidler2015} & 2621.6 & \textbf{2540.3} & 2.94, 50.0 \\
Amorphous pyroxene (MgSiO$_3$) & \citet{Dorschner1995} & \textbf{2914.1} & 2924.9 & 3.81, 17.8 \\
Metallic iron & \citet{HenningStognienko1996} & \textbf{3980.3} & 3993.6 & 0.22, 4.9 \\
Quartz, 928 K & \citet{Zeidler2013} & 4764.3 & \textbf{4735.3} & 0.08, 13.8 \\
\midrule
San Carlos olivine, 738 K, solid spheres & \citet{Zeidler2015} & \multicolumn{2}{c}{567.1} & 1.36, 23.1 \\
Best power law in wavelength & \nodata & \multicolumn{2}{c}{4505.8} & \nodata \\
Gray (wavelength-independent) & \nodata & \multicolumn{2}{c}{4801.4} & \nodata \\
\bottomrule
\end{tabular}

\vspace{8pt}
\begin{tabular}{llrr}
\multicolumn{4}{l}{\textbf{(b) Sensitivity: best San Carlos template and best silicon carbide model under alternative choices}} \\
\toprule
Variant & Best San Carlos template, $\fmax$ & $\chisq$ & $\chisq$, best SiC \\
\midrule
Primary (shrinkage covariance, 29 channels) & San Carlos 551 K, 0.8 & 163.1 & 634.2 \\
Covariance from adjacent-pair means & San Carlos 551 K, 0.8 & 120.8 & 468.7 \\
Diagonal uncertainties & San Carlos 300 K, 0.8 & 154.6 & 591.9 \\
Channels at $\geq 6.75\,\mu$m only (22) & San Carlos 300 K, 0.8 & 138.1 & 540.5 \\
Channels at $\geq 7.0\,\mu$m only (21) & San Carlos 300 K, 0.8 & 119.7 & 537.5 \\
Without the two broad red channels (27) & San Carlos 551 K, 0.8 & 128.2 & 591.0 \\
Transit 1 alone & San Carlos 551 K, 0.8 & 123.7 & 413.0 \\
Transit 2 alone & San Carlos 738 K, 0.6 & 118.5 & 266.6 \\
Linear trend & San Carlos 738 K, 0.6 & 218.3 & 636.1 \\
Quadratic trend & San Carlos 928 K, 0.8 & 643.2 & 599.8 \\
Box aperture, half-width 4 pixels & San Carlos 738 K, 0.6 & 64.5 & 197.8 \\
Same-row A/B ratio & San Carlos 551 K, 0.8 & 13.8 & 19.5 \\
Finite stellar disk (forward scattering) & San Carlos 738 K, 0.6 & 163.5 & 594.3 \\
Thermal emission, 1500 K grains & San Carlos 551 K, 0.8 & 140.8 & 690.2 \\
Finite disk and 1000 K emission & San Carlos 928 K, 0.6 & 160.3 & 625.7 \\
Model shifted by $-0.10\,\mu$m & San Carlos 738 K, 0.8 & 155.7 & 579.8 \\
Model shifted by $+0.06\,\mu$m & San Carlos 300 K, 0.8 & 177.4 & 658.0 \\
16-node quadrature over void fraction & San Carlos 551 K, 0.8 & 174.5 & 648.4 \\
\bottomrule
\end{tabular}

\vspace{8pt}
\begin{tabular}{lr}
\multicolumn{2}{l}{\textbf{(c) Mixtures of the joint spectrum, and prediction of one transit from the other with one free scale}} \\
\toprule
Model & $\chisq$ \\
\midrule
Non-negative mixture of the whole library & 59.2 \\
Non-negative mixture, San Carlos templates only & 79.6 \\
Non-negative mixture without San Carlos templates & 86.8 \\
Non-negative mixture without crystalline olivine & 309.4 \\
Two components, San Carlos templates & 128.7 \\
Two components without crystalline olivine & 473.6 \\
\midrule
Train on transit 1, predict transit 2: San Carlos & 157.5 \\
Train on transit 1, predict transit 2: no crystalline olivine & 269.8 \\
Train on transit 2, predict transit 1: San Carlos & 202.7 \\
Train on transit 2, predict transit 1: no crystalline olivine & 347.2 \\
\bottomrule
\end{tabular}
\par\vspace{4pt}
\parbox{0.96\textwidth}{\footnotesize \textsc{Note}---(a) The smaller $\chisq$ of each material is in bold; the radii are the centers of the two lognormal size distributions of that fit. (b) The number of channels is given in parentheses where it differs from 29; under the quadratic trend silicon carbide has the smaller $\chisq$. All values are descriptive losses under an estimated covariance (Section~\ref{sec:model}), and models of different dimension cannot be compared through them directly.}
\end{table*}

\subsection{Degeneracies of the preferred model} \label{sec:degeneracies}

Table~\ref{tab:minerals}(b) lists how the preferred template changes under alternative, defensible choices. The pattern is consistent: the family is stable, and the member is not.

\emph{Noise model and channels.} The adjacent-pair covariance keeps the 551~K template. Diagonal errors select the 300~K template, as do fits restricted to wavelengths of 6.75\um\ and longer or 7.0\um\ and longer, which avoid the spliced short-wavelength constants.

\emph{Transit.} T1 alone prefers 551~K with $\fmax=0.8$, and T2 alone prefers 738~K with $\fmax=0.6$.

\begin{figure*}
\centering
\includegraphics[width=\textwidth]{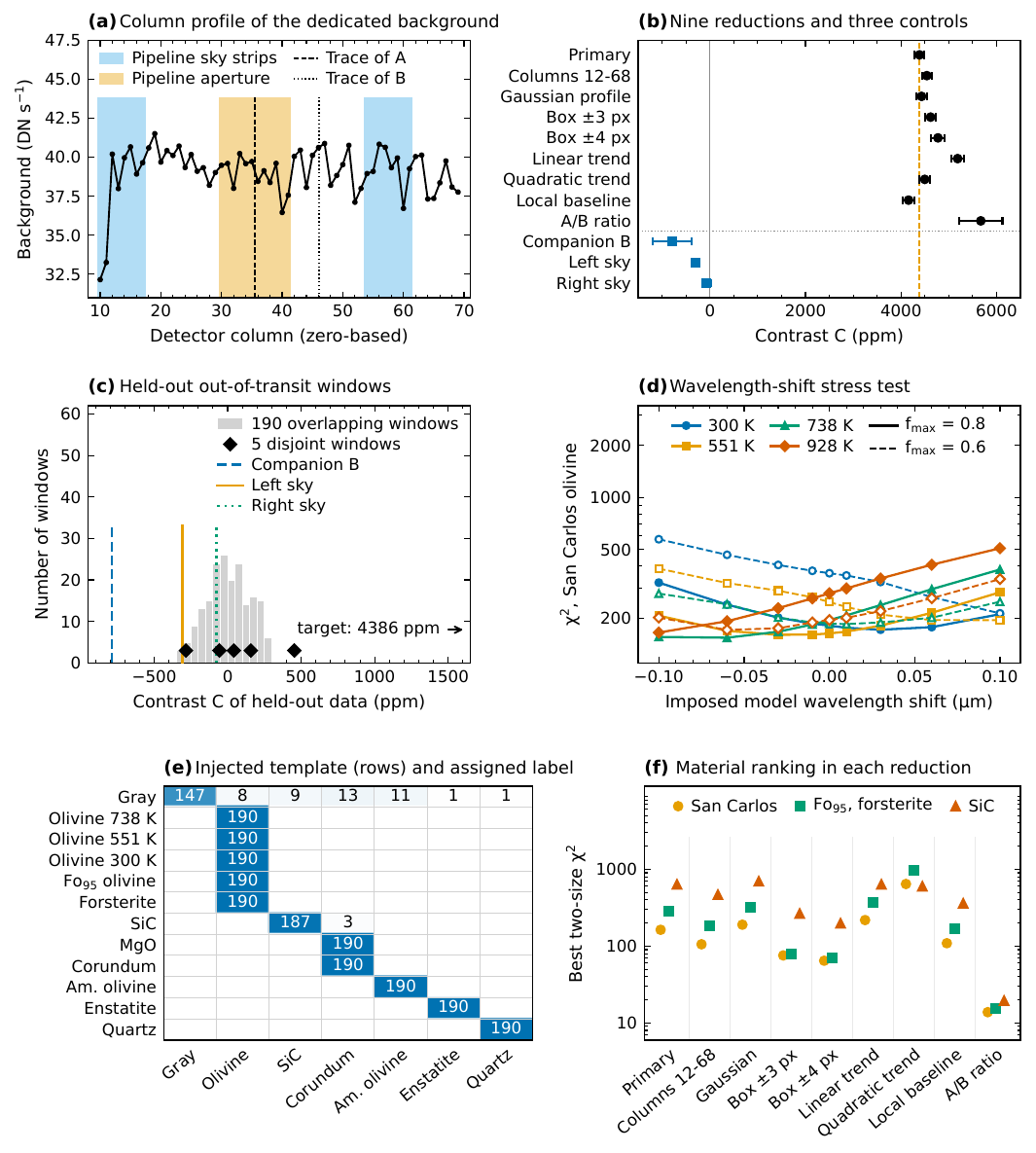}
\caption{Controls, null tests, and systematic sensitivities. (a) Column profile of the dedicated background (rows at 11.4--12.5\um) with the pipeline sky strips and aperture and the traces of A and B. (b) Contrast $C$ for the nine reductions and three controls of Table~\ref{tab:reductions}; the dashed line marks the primary value. (c) Contrast of held-out out-of-transit windows and of the on-detector controls; the target value lies far outside the panel. (d) $\chisq$ of the four San Carlos temperatures against an imposed wavelength shift of the models. (e) Labels assigned by the evaluator (columns) to 190 injections of each template (rows). (f) $\chisq$ of the best two-size model of three material families in each reduction. \label{fig:controls}}
\end{figure*}

\emph{Detrending and extraction.} A linear trend and the wider box aperture select 738~K. Under the quadratic trend the best silicon carbide pair ($\chisq=600$) is preferred to the best San Carlos pair (643), with both fitting poorly. In the same-row A/B reduction all models fit within the inflated errors (14 for olivine, 20 for silicon carbide, and 13 for a mixture without any crystalline olivine), so that reduction has no power to discriminate. Figure~\ref{fig:controls}f shows the three leading families in all nine reductions.

\emph{Instrument model.} Scaling the resolving power by 0.7 or 1.3 leaves the ranking unchanged. A wavelength shift of the models (Figure~\ref{fig:controls}d) changes the preferred temperature from 738~K at $-0.10$\um\ to 300~K at $+0.06$\um, because the band positions of olivine move with lattice temperature by amounts comparable to plausible calibration shifts.

\emph{Radiative transfer.} Subtracting thermal emission by grains at 600--2000~K keeps the 551~K template. Returning forward-scattered light from a finite stellar disk, with a Henyey--Greenstein phase function \citep{HenyeyGreenstein1941}, selects 738~K, or 928~K when combined with 1000~K emission. Allowing finite optical depth, by profiling a covering fraction, improves the 738~K, $\fmax=0.6$ model from 186.1 to 142.2 at a mean optical depth of about 0.27, below the best optically thin value. A numerically finer average over the vacuum fraction changes $\chisq$ of the preferred model from 163.1 to 174.5.

Each of the four laboratory temperatures is thus preferred under some reasonable choice. I conclude that the data, as analyzed here, do not yield a lattice temperature or a credible interval for one. The same holds for the composition within the olivine family. San Carlos olivine has ${\rm Mg}/({\rm Mg}+{\rm Fe})=0.89$, and it fits better than the two more magnesian samples in all nine reductions, by a wide margin in six of them and marginally in the two box apertures and the A/B ratio. But the three samples come from different laboratory measurements with different spectral coverage, they do not form a controlled sequence in iron content, and the differences among them are comparable to those produced by grain shape. An iron content of exactly ${\rm Fo}_{89}$, and with it a mantle-like provenance of the dust, is a hypothesis that these fits motivate but do not establish. The clear failure of fayalite does indicate that iron-rich olivine is disfavored under this model.

\subsection{Mixtures and prediction of one transit from the other}

Table~\ref{tab:minerals}(c) summarizes non-negative mixtures. A free mixture of the whole library reaches $\chisq=59.2$, San Carlos templates alone reach 79.6, and the library without San Carlos but with the other crystalline olivines reaches 86.8. Removing all crystalline olivine raises the loss to 309.4. With only two components the corresponding values are 128.7 and 473.6. These models differ in dimension, so the differences cannot be converted into significances, but the role of crystalline olivine does not depend on the restriction to a single material.

A stricter test is to train the mixture weights on one transit and predict the other with one free amplitude. Training San Carlos templates on T1 predicts T2 with $\chisq=157.5$, against 269.8 for the library without crystalline olivine. In the reverse direction the values are 202.7 and 347.2. The olivine models thus transfer better between the transits in both directions. The two transits are not independent experiments, however. They share the baseline, the instrument, and the reduction, and without the free amplitude the prediction of T2 from T1 degrades to 476.6.

\section{Chromatic Timing, Disjoint Phase Zones, and Grain-Size Gradient} \label{sec:timing}

\begin{table*}[tp]
\centering
\caption{Red-minus-blue centroid lags on phase windows shared by both transits (minutes)} \label{tab:timing}
\footnotesize
\begin{tabular}{lrrrr}
\toprule
 & \multicolumn{2}{c}{Wide window $[-0.0989, +0.0448]$} & \multicolumn{2}{c}{Narrow window $[-0.0840, +0.0298]$} \\
\cmidrule(lr){2-3}\cmidrule(lr){4-5}
Product and estimator & T1 & T2 & T1 & T2 \\
\midrule
Two-source extraction, 55 minute segments & $+26.44 \pm 5.86$ & $+17.03 \pm 2.73$ & $+17.70 \pm 3.69$ & $+11.75 \pm 1.79$ \\
X1DINTS, 5.5 minute bins & $+24.66 \pm 4.07$ & $+19.27 \pm 2.97$ & $+17.73 \pm 2.67$ & $+13.01 \pm 2.21$ \\
\midrule
Achromatic null, two-source extraction & $[-5.44, +8.08]$ & $[-5.44, +5.05]$ & $[-3.64, +5.44]$ & $[-3.34, +3.13]$ \\
Achromatic null, X1DINTS & $[-4.42, +5.50]$ & $[-5.20, +5.63]$ & $[-2.98, +3.88]$ & $[-3.88, +3.93]$ \\
\midrule
X1DINTS, 2.7 minute bins & $+23.09$ & $+19.77$ & $+16.98$ & $+13.03$ \\
X1DINTS, 5.5 minute bins, centers inside window & $+24.74$ & $+19.36$ & $+17.77$ & $+12.99$ \\
Two-source extraction, centers inside window & $+27.83$ & $+17.80$ & $+21.41$ & $+7.38$ \\
X1DINTS, 5.5 minute bins, linear trend & $+14.45$ & $+19.09$ & $+11.74$ & $+12.86$ \\
X1DINTS, 5.5 minute bins, quadratic trend & $+17.85$ & $+19.52$ & $+13.96$ & $+13.16$ \\
Range over the nine reductions of Table~\ref{tab:reductions} & $+6.55$ to $+38.80$ & $+14.89$ to $+19.56$ & $+5.28$ to $+25.57$ & $+9.86$ to $+13.39$ \\
\bottomrule
\end{tabular}
\par\vspace{4pt}
\parbox{0.96\textwidth}{\footnotesize \textsc{Note}---The first two rows are the measurements, with fractional exposure overlap and the default trend; uncertainties are standard deviations of block-refit simulations with blocks of four 55 minute segments or 20 sub-bins of 5.5 minutes. The null rows give the central 95\% range of the lag when both bands are assigned the same temporal profile and passed through the same simulation. The remaining rows are sensitivities without separate uncertainties.}
\end{table*}

\subsection{Band light curves and the centroid lag}

\begin{figure*}
\centering
\includegraphics[width=\textwidth]{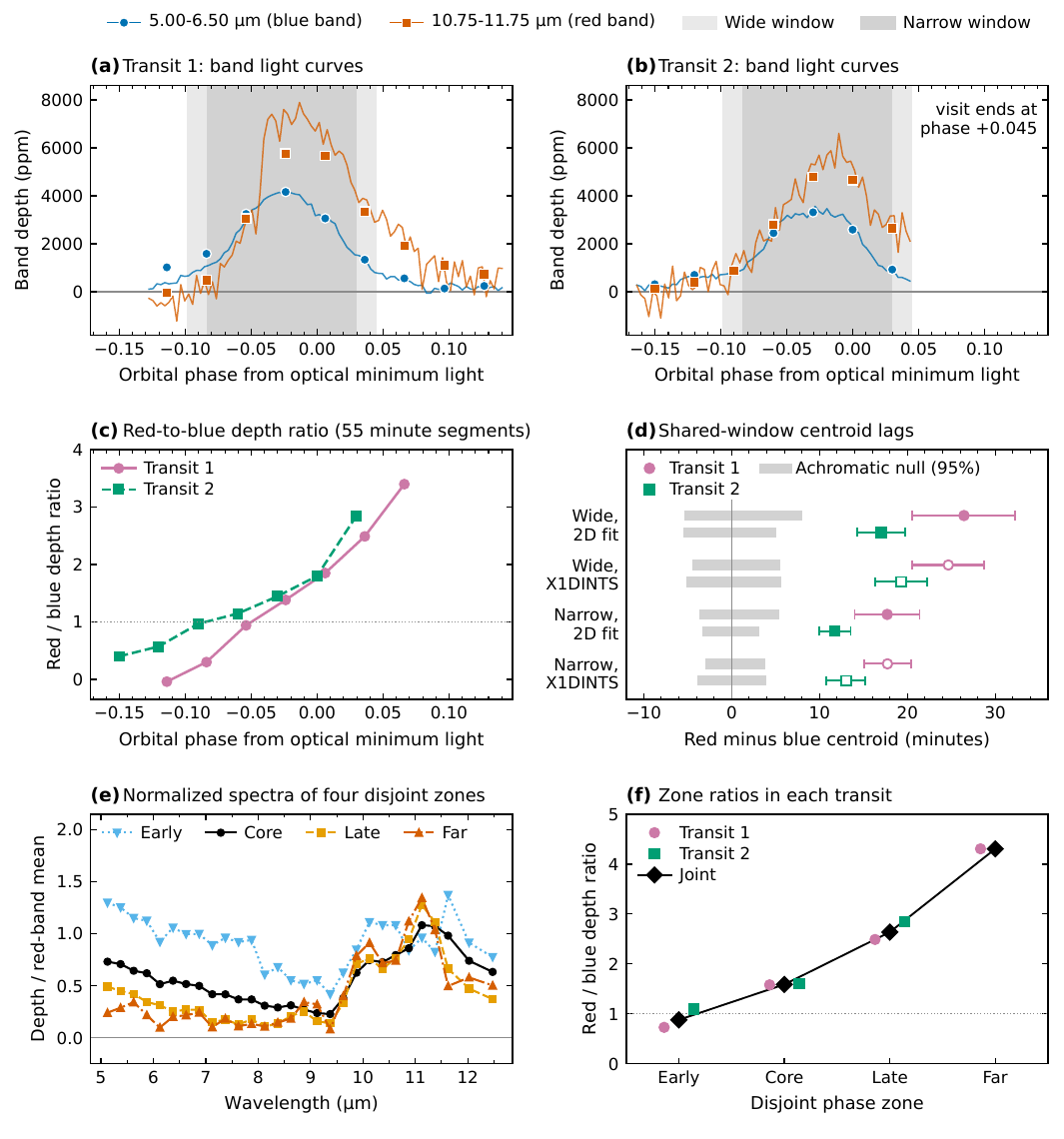}
\caption{Chromatic timing and phase-resolved spectra. (a, b) Depth in the blue (5.00--6.50\um) and red (10.75--11.75\um) bands through the first and second transit. Thin lines are the pipeline X1DINTS series at 5.5 minute cadence and symbols are the 55 minute segments of the two-source extraction; the two differ in amplitude in the red band (Section~\ref{sec:x1d}). Shading marks the wide and narrow phase windows shared by both transits. (c) Ratio of red to blue depth in the segments with a blue depth above 300 ppm. (d) Red-minus-blue centroid lags of Table~\ref{tab:timing} with $1\sigma$ block-refit uncertainties (filled symbols: two-source extraction; open symbols: X1DINTS); gray bars are the central 95\% ranges of the matched achromatic null. (e) Spectra of four disjoint phase zones, each normalized to its mean in the red band. (f) Ratio of red to blue depth in the zones, for each transit and jointly; the far zone is covered only in the first transit. \label{fig:timing}}
\end{figure*}

The spectrum changes systematically through each transit. I define a blue band as the mean of the six channels at 5.00--6.50\um\ and a red band as the mean of the four channels at 10.75--11.75\um. Figure~\ref{fig:timing}a--b shows their light curves from both products. The blue depth rises first and has largely recovered while the red depth is still large. The ratio of red to blue depth increases monotonically through both events (Figure~\ref{fig:timing}c): from 0.30 to 3.40 over segments 2--7 of T1, and from 0.40 to 2.85 over segments 33--39 of T2. Over segments 2--7 and 34--39 the ratio is strictly increasing in both transits in seven of the nine reductions, the exceptions being the local baselines and the A/B ratio.

To express this as a single number that can be compared between transits and between products, I use the depth-weighted centroid of each band inside a fixed phase window $W$,
\begin{equation}
t_{\rm c} = \frac{\sum_i D_i\, t_i\, \Delta_i}{\sum_i D_i\, \Delta_i}, \qquad \Delta t \equiv t_{\rm c}^{\rm red} - t_{\rm c}^{\rm blue},
\end{equation}
where $D_i$ is the band depth of sample $i$, $\Delta_i$ is the part of its exposure that falls inside $W$, and $t_i$ is the midpoint of that part. Negative depths are kept. The second transit is observed only to phase $+0.045$, where the visit ends, so its egress is incomplete. The windows are therefore fixed to the phase ranges covered in both transits: a wide window, $[-0.0989, +0.0448]$, which is the intersection of the five-segment spans around each transit, and a narrow window, $[-0.0840, +0.0298]$, which is the common span of the segment centers. No missing egress is extrapolated.

Table~\ref{tab:timing} and Figure~\ref{fig:timing}d give the result. On the wide window the red centroid follows the blue one by $26.44\pm5.86$ minutes in T1 and by $17.03\pm2.73$ minutes in T2. On the narrow window the lags are $17.70\pm3.69$ and $11.75\pm1.79$ minutes. The X1DINTS light curves, which have ten times finer sampling and an independent extraction, give $24.66\pm4.07$ and $19.27\pm2.97$ minutes (wide) and $17.73\pm2.67$ and $13.01\pm2.21$ minutes (narrow). The quoted uncertainties are standard deviations of the block-refit simulations of Section~\ref{sec:depths}, for blocks of four segments or 20 sub-bins. For the wide window the other block lengths give 5.0--5.9 minutes (T1) and 2.6--3.0 minutes (T2).

\subsection{Achromatic null and sensitivity} \label{sec:lagnull}

A truncated window, a ramp, and correlated noise could in principle produce an apparent lag from an achromatic event. I test this with a matched null in which both bands are given the same temporal profile (that of the blue band, scaled by the mean spectrum) and are passed through the same block-refit simulation. The central 95\% ranges of the null lags are listed in Table~\ref{tab:timing}. They are centered within 2 minutes of zero and extend to at most 8.1 minutes. In none of the simulations (1000--2000 draws per block length for the RATE series and 512--1024 for X1DINTS) does the null reach the observed lag, in either window, either transit, or either product. These simulations describe sensitivity to the pool of out-of-transit residuals; they are not global false-alarm probabilities, since the bands and windows were chosen with knowledge of the data.

The sign of the lag is stable and its amplitude is not. The lower part of Table~\ref{tab:timing} shows that selecting only samples whose centers fall inside the window, halving the bin size, or changing the trend moves the lags by several minutes. Over the nine reductions of Table~\ref{tab:reductions} the wide-window lag ranges from 6.6 to 38.8 minutes in T1 and from 14.9 to 19.6 minutes in T2. The first transit is the more sensitive because its early side depends on the settling ramp and on the single anchor segment. In particular, the difference between the T1 and T2 lags in the primary reduction is not robust: with a linear or quadratic trend the X1DINTS lags of the two transits agree to within 5 minutes. The perturbations of Section~\ref{sec:systematics} (nuisance decorrelation, a changed companion contribution, and a chromatic thermal tilt) move the wide-window lags only within 24.0--27.8 minutes (T1) and 16.1--18.0 minutes (T2).

The lag also depends on the window by construction. Extending the T1 window to segments 2--8 gives $41.6\pm6.4$ minutes, and to segments 1--9 gives 56.7 minutes, because the red absorption persists into the trailing tail. The numbers in Table~\ref{tab:timing} are therefore differential statistics on a stated support. They measure neither an onset time nor a travel time of grains.

\subsection{Disjoint phase zones}

A complementary description uses spectra of disjoint groups of segments: an early zone (segments 2, 3, 35, and 36), the core (4, 5, 37, and 38), a late zone (6 and 39), and a far zone (7 and 8), which is covered only in T1. Figure~\ref{fig:timing}e shows the zone spectra normalized in the red band, and Figure~\ref{fig:timing}f the band ratios. The ratio of red to blue depth is 0.88, 1.59, 2.64, and 4.31 in the four zones. The trend is present in each transit separately (0.73, 1.58, and 2.49 in T1 and 1.10, 1.60, and 2.85 in T2 for the first three zones). In the early zone the spectrum is nearly flat with a weak feature, and in the far zone the blue continuum has almost vanished while the 10--12\um\ band remains.

In the language of the dust model, a declining blue continuum relative to the band indicates smaller grains. Fitting each zone with one lognormal population of the 738~K olivine plus a gray term gives central radii of 3.81, 1.36, 1.05, and 0.29\um\ for $\fmax=0.6$, and 3.81, 1.76, 1.05, and 0.08\um\ for $\fmax=0.8$, where the last value is the lower edge of the grid. Taken at face value this is a monotonic decline of the characteristic grain size from the leading side of the transit to the trailing tail.

\subsection{Size, opacity, and the question of radiation pressure} \label{sec:causality}

The size sequence is a model-dependent description, for two reasons. First, the zone fits are poor: the losses are 299, 218, 111, and 48 for the four zones with $\fmax=0.6$, on 29 channels each. Second, a different model accounts for much of the same trend. If all zones contain grains of a single size (1.36\um) and differ only in optical depth and in a gray floor, the saturation of the band in the denser zones also flattens the spectrum toward the core. The total loss over the four zones is 814 for this common-size model and 675 for the variable-size model with $\fmax=0.6$ (1006 and 832 with $\fmax=0.8$). The variable-size model is preferred, by about 20\%, but neither model fits, and the comparison does not exclude a combination of the two. A finite optical depth was also found to improve the fit of the core spectrum (Section~\ref{sec:degeneracies}).

The causal reading is more uncertain still. Small grains experience a larger ratio $\beta$ of radiation pressure to gravity \citep{Burns1979}: for a stellar-spectrum-weighted pressure efficiency and a density of 3~g~cm$^{-3}$, I find $\beta=0.16$, 0.049, and 0.0086 for radii of 0.29, 1.05, and 3.81\um. Radiation pressure would therefore sort grains by size along the trailing tail in the observed sense, as \citet{Hon2025} already discussed for the optical tails. To see whether the present data can test this, I fitted an illustrative model that integrates the orbits of grains released from the planet with a choice of radiation pressure, launch velocity, and finite lifetime, trained it on one transit, and scored it on the other. With radiation pressure alone the cross-transit losses are 124 (training on T1) and 299 (training on T2). Adding freedom in the launch velocity lowers them to 85 and 213, and adding a finite lifetime to 74 and 166. Models with launch and lifetime freedom but without radiation pressure score 177--210 and 500--584. Radiation pressure thus helps, but the result depends as strongly on the launch assumptions, the two directions of prediction disagree, and the model omits planetary gravity, collisions, sublimation physics, limb darkening, and a variable supply of dust. Progressive sublimation of grains along the tail, or a dependence of the launched size distribution on time, would produce the same sign of the trend. The data establish that the red side of the spectrum lags the blue side; they do not establish why.

\section{Detector Controls, Null Tests, and Systematic Bounds} \label{sec:controls}

\subsection{Companion star and sky regions} \label{sec:bsky}

Three control spectra are extracted from the same detector rows and the same images as the host: the companion B, from the two-source fit, and two sky regions, at columns 18--25 on the far side of A and at columns 58--66 beyond B. They are processed with the same trend model and expressed in units of the host flux. Table~\ref{tab:reductions} and Figure~\ref{fig:controls}b give their contrasts: $-788\pm409$ ppm (B), $-309\pm81$ ppm (left sky), and $-77\pm91$ ppm (right sky). None shows a positive contrast, and none approaches the 4386 ppm of the host.

Two features of the controls call for caution. The left-sky contrast is negative at 3.8 times its internal scatter. Its band depths during the transits are $+67$ ppm (blue) and $-213$ ppm (red). A small fraction of the light of A in the wing, or an oversubtracted profile, would produce a negative copy of the host signal of this kind; at 7\% of $C$ it is too small to create the feature, but it shows that the spatial model is imperfect at the level of a few hundred ppm. The companion also shows negative contrasts of $-936.5$ to $-1625.4$ ppm in individual segments early in the visit (segments 2, 9, and 10), comparable to its own noise but not obviously random. Neither effect resembles the signal of A in sign or shape.

\subsection{Held-out windows and a leakage test} \label{sec:heldout}

To ask how often the analysis produces a feature like that of A where none is expected, I apply it to windows of out-of-transit data. For each window the scored segments are excluded from every step that could carry information: the spatial profile, the trace fit, the response weights, the normalization, the trend, and the covariance. A direct leakage test confirms the isolation: perturbing only the withheld pixels changes the held-out spectrum by 20,218 ppm on average and leaves the training fit, the projection, the weights, and the covariance exactly unchanged. Applied to the target itself, the held-out estimator reproduces $C$ to within 0.002 ppm.

Five disjoint windows of four segments (starting at segments 10, 14, 18, 22, and 26) and a larger set of 190 overlapping windows built from pairs of adjacent segments are scored (Figure~\ref{fig:controls}c). The largest contrast is $+453$ ppm among the disjoint windows and $+294$ ppm among the overlapping ones. Each window is also classified by a small evaluator that fits one size distribution plus a gray term for six template materials and returns ``gray'' unless the improvement over gray exceeds 10. It labels 1 of 5 disjoint and 6 of 190 overlapping windows as olivine, with improvements over gray of at most 216 and 29. For the target the improvement is 4447, and the margin over the best rival material is 329. No control window approaches the target in contrast or in improvement over gray.

These counts are not a significance. The 190 windows reuse the same frames, the controls interpolate the trend where the target extrapolates it, and the choice of statistic was retrospective. The test shows that the pipeline does not routinely manufacture the feature from out-of-transit data of this visit, and no more.

\subsection{Injection and recovery}

The same evaluator is tested on injected signals. Model spectra with a mean depth of 3500 ppm, of which 40\% is gray, are added after extraction to each of the 190 control windows (Figure~\ref{fig:controls}e). Gray injections are labeled gray in 147 of 190 cases. Silicon carbide is recovered in 187 cases, and amorphous olivine, corundum, enstatite, and quartz in all 190. All five crystalline olivine injections are labeled olivine in 190 of 190 cases, including the four that are not in the evaluator's dictionary (San Carlos at 300 and 551~K with $\fmax=0.8$, and the two other magnesium-rich olivines), and periclase is labeled corundum in every case. The evaluator therefore separates families of materials at this amplitude but does not distinguish among olivine samples, in line with Section~\ref{sec:degeneracies}. The injections are made after extraction and test the labeling conditional on the dictionary; they do not measure detection efficiency at the detector level.

\subsection{Secondary eclipse}

Segments 20--22 cover orbital phase 0.5. With these segments excluded from the spatial and temporal fits, the signed depth relative to the remaining reference is $-154$ ppm at 5--8\um\ and $-104$ ppm at 8--12\um. A linear trend gives $-142$ and $-122$ ppm, and a quadratic trend $-123$ and $-46$ ppm. Null samples built from intact runs of three reference segments have standard deviations of 48 and 70 ppm in the two bands. The values are negative, that is, they correspond to a brightening and not to an eclipse. The blue value is three times its null scatter and deserves scrutiny; a residual curvature of the baseline in the middle of the visit is the simplest explanation, and it is a reminder that the trend model is imperfect at the level of 100--150 ppm. There is no positive eclipse signal, and I do not derive an upper limit, because the null distribution is not calibrated for coverage.

\subsection{Bounds on systematic effects} \label{sec:systematics}

Several perturbations bound specific systematic effects on the primary reduction. (i) Decorrelating every channel against the out-of-transit variations of B, of the two sky regions, and of the trace centroid changes $C$ to between 4355 and 4400 ppm. (ii) Adding or subtracting 20\% of the light curve of B, as a model of imperfect deblending, changes $C$ to 4191 or 4599 ppm. (iii) A chromatic tilt through the events with the color of thermal emission at 600--2000~K and an amplitude of 200 ppm changes $C$ by less than 10 ppm. (iv) Unocculted stellar regions at 2800--5000~K covering 10\%--50\% of the disk rescale $C$ to between 3434 and 4639 ppm, while a gray transit of 3500 ppm would acquire an apparent contrast of only $-37$ to $+6$ ppm; stellar heterogeneity can therefore change the amplitude of the feature but cannot create it. The corresponding lags are given in Section~\ref{sec:lagnull}.

The reduction that fails is the differential one. In the same-row A/B ratio the contrast is $5670\pm453$ ppm, the two-transit correlation is lost, and the wide-window lag of T1 drops to 6.6 minutes while that of T2 remains at 14.9 minutes (Table~\ref{tab:reductions}). The companion is four to seven times fainter, is dispersed at different wavelengths in the same rows, and has its own structure early in the visit, so this ratio is a stress test and not a preferred estimator. It nevertheless marks the limit of what has been shown: the contrast survives it, and the repeatability of the detailed shape and the T1 lag do not.

\section{Discussion and Falsifiable Predictions} \label{sec:disc}

\subsection{What is established and what is conditional}

Two results survive every test applied here except the differential A/B stress test. The first is spectral. In two consecutive transits the depth at 11.0--11.5\um\ exceeds the depth at 9.0--9.25\um\ by about 4400 ppm, with the same overall spectral shape. The contrast is present in all nine reductions, with values from 4157 to 5670 ppm, is absent from the companion, the sky, and held-out data, and cannot be produced by stellar heterogeneity or by plausible deblending errors. Its amplitude is uncertain at the 10\%--30\% level because of extraction differences in the red. The second result is temporal. The absorption in the 10.75--11.75\um\ band is centered later than the absorption at 5.00--6.50\um, in both transits, in both products, and on both shared windows. The sign is robust. The amplitude, between about 12 and 26 minutes on the stated windows, depends on the window, the trend, and the transit.

Both results agree qualitatively with what the observing team has reported \citep{Tusay2026CS23,Hon2026EXO6}: a strong mid-infrared feature and grain properties that evolve along the tail. They are also in line with the expectation that the tails of disintegrating planets carry magnesium silicates \citep{Bodman2018,Okuya2020,Tusay2025}.

The following statements are hypotheses that the data motivate but do not establish. (1) The carrier is crystalline olivine. This is the best-supported of the five, since the family is preferred in eight of nine reductions (without discriminating power in one of them) and transfers between transits, but it rests on a library of 16 materials, on poor absolute fits, and on an unexplained residual at the 9.4--10\um\ edge; under quadratic detrending silicon carbide is formally preferred. (2) The olivine has the composition ${\rm Fo}_{89}$ of the San Carlos sample. (3) The dust has a mantle provenance. (4) The grains have a particular lattice temperature; every one of the four laboratory temperatures is preferred under some choice of covariance, channels, wavelength shift, or radiative-transfer treatment. (5) The grain size decreases along the tail, and radiation pressure is the cause; optical-depth effects reproduce part of the trend, and sublimation or time-variable launch conditions predict the same sign. The measurements of Sections~\ref{sec:spec} and \ref{sec:timing} stand independently of whether these hypotheses survive.

\subsection{Limitations}

The main limitations are the following. The analysis is retrospective, and no independent epoch was held out. The two transits were observed in one visit and share one baseline, one settling ramp, and one detector state, so they are less independent than two visits would be. The second transit lacks egress, which restricts the timing to truncated windows. The baseline rests on a single anchor segment before the first transit that may itself contain dust. The covariance is estimated from 23 spectra. The two extraction products disagree in the red by more than their internal errors, and the cause has not been identified. The analysis starts from count-rate images and so cannot test effects at the level of individual detector groups. The optical model uses simple shapes, a small library, and laboratory constants that were spliced at short wavelengths. Finally, the search for earlier public reports of these observations was bounded, and other presentations may exist.

\subsection{Falsifiable predictions and future tests}

The benchmark is useful to the extent that it can fail. Before any new epoch is examined, the bands, phase windows, reference segments, extraction, and competing models of this paper should be regarded as fixed; they are frozen in the archived code. The following outcomes would then count against the results.

\emph{1. A third transit.} A further MIRI/LRS transit, reduced with the frozen configuration, should show a positive contrast $C$ with a minimum near 9.2\um\ and a maximum near 11.2\um, and a positive red-minus-blue centroid lag on both fixed windows. Because the dust production varies, the amplitude of $C$ is not predicted, but its sign and the spectral shape are. An achromatic event of comparable depth, with $C$ consistent with zero or a lag inside the null range of Table~\ref{tab:timing}, would contradict the repeating interpretation. Separate visits will also require an explicit model of variability before amplitudes are compared.

\emph{2. Controls.} In any such visit the companion and the sky regions should again show no positive contrast. A repeatable control signal as strong as that of the host would attribute the feature to the instrument.

\emph{3. Long-wavelength bands.} Crystalline olivine has further bands near 16, 19, and 23\um, whose positions and strengths depend on iron content and temperature \citep{Koike2003,Koike2006}. The models fitted here at 5--12.65\um\ fix the size distribution and the sample, and therefore predict these bands without any retuning; silicon carbide predicts none of them, and amorphous silicates predict only a broad band near 18\um. The MIRI medium-resolution spectrometer \citep{Wells2015,Argyriou2023} covers these wavelengths. The absence of the three bands at the predicted strengths, if the sensitivity and the timing allow the measurement, would rule out the olivine identification; their presence at shifted positions would constrain the composition and temperature far better than the present data can.

\emph{4. Full ingress and far egress.} A visit that covers the whole event should show the ratio of red to blue depth rising monotonically from below unity at ingress to several at far egress, as in the one far zone observed here (4.31). It would also remove the truncation of the timing windows and allow the lag to be measured on the full event.

\emph{5. Simultaneous optical or near-infrared photometry.} The variable-size and the common-size descriptions of Section~\ref{sec:causality} differ at short wavelengths. If the late and far zones are dominated by grains smaller than about 1\um, the ratio of optical to 5\um\ depth should rise along the tail; if the zones differ mainly in optical depth, it should stay nearly constant. Simultaneous photometry would also provide a baseline that is independent of the MIRI ramp.

\emph{6. Group-level detector checks.} A reduction from the uncalibrated ramps should test whether the negative left-sky contrast, the early structure in the companion, the negative blue excursion at secondary eclipse, and the disagreement between the two extractions in the red originate in detector effects. A source-specific calibration of the two overlapping traces would address the largest uncertainty in the amplitude of $C$.

\section{Summary and Reproducibility} \label{sec:summary}

I have reanalyzed the public JWST MIRI/LRS slitless time series of two consecutive transits of \target\ (GO~8739), independently of the observing team and using only public archive products. The observing team discovered the planet \citep{Hon2025} and first reported the mid-infrared spectroscopy, its sharp feature, and the evolution of the grains along the tail \citep{Tusay2026CS23,Hon2026EXO6}. The contribution of this paper is a quantitative and reproducible benchmark:

1. The one-based extraction limits map to detector rows \texttt{[7:395]}, with a median residual of $+0.0268$ pixel against the reference trace; the host and companion are Gaia DR3 2700378125204437760 and 2700378125203895808.

2. The contrast between 11.0--11.5\um\ and 9.0--9.25\um\ is 4407.66 and 4365.15 ppm in the two transits and 4386.41 ppm jointly, with an internal scatter of 106 ppm, an adjacent-pair scatter of 122 ppm, and a block-refit scatter of 252 ppm. The two 29-channel spectra correlate with $r=0.95416$. Nine reductions give contrasts of 4157--5670 ppm.

3. The 10.75--11.75\um\ absorption is centered later than the 5.00--6.50\um\ absorption by $26.44\pm5.86$ and $17.03\pm2.73$ minutes on the wide shared window and by $17.70\pm3.69$ and $11.75\pm1.79$ minutes on the narrow one, with consistent values from the pipeline spectra. A matched achromatic null does not reach these values. The ratio of red to blue depth rises from 0.88 to 4.31 across four disjoint phase zones.

4. The companion ($-788\pm409$ ppm), the left sky ($-309\pm81$ ppm), and the right sky ($-77\pm91$ ppm) show no positive contrast; 1 of 5 disjoint and 6 of 190 overlapping held-out windows receive an olivine label, none with a contrast above 453 ppm; and there is no positive secondary-eclipse signal. The negative left-sky contrast, the negative blue excursion of $-154$ ppm at secondary eclipse, and the failure of the same-row A/B reduction to reproduce the spectral shape are open cautions.

5. Among 16 materials, crystalline magnesium-rich olivine fits best ($\chisq=163.1$ for 25 nominal degrees of freedom, against 634.2 for silicon carbide and 4801.4 for a gray model), but not acceptably. The exact composition, a mantle origin, the lattice temperature, the grain-size sequence, and radiation pressure as its cause remain model-dependent hypotheses.

The complete analysis is archived at Zenodo \citep[doi:\href{https://doi.org/10.5281/zenodo.25259550}{10.5281/zenodo.25259550};][]{JimenezAlba2026} and mirrored at \url{https://github.com/Belzedar94/jwst-miri-bd05-4868-ab-archival-reanalysis} (release v1.0.0), with a project page at \url{https://skydex.org/jwst-miri-bd05-4868-ab-archival-reanalysis}. The archive contains the original RATE and background images, compact lossless extracts of the X1DINTS spectra, the optical constants, the source records for the prior disclosures, all code, a machine-readable results file from which every number, table, and figure in this paper is generated, and a verifier that replays the analysis offline, without network access, and compares the results with the archived values.

\section*{Acknowledgments}
I thank Marc Hon, Nick Tusay, and the GO~8739 team for designing and obtaining these observations; this work would not exist without their program, and it is not a substitute for their analysis. This work is based on observations made with the NASA/ESA/CSA James Webb Space Telescope. The data were obtained from the Mikulski Archive for Space Telescopes (MAST) at the Space Telescope Science Institute, which is operated by the Association of Universities for Research in Astronomy, Inc., under NASA contract NAS 5-03127 for JWST. These observations are associated with program GO~8739. This work has made use of data from the European Space Agency (ESA) mission Gaia (\url{https://www.cosmos.esa.int/gaia}), processed by the Gaia Data Processing and Analysis Consortium (DPAC, \url{https://www.cosmos.esa.int/web/gaia/dpac/consortium}). Funding for the DPAC has been provided by national institutions, in particular the institutions participating in the Gaia Multilateral Agreement. I am grateful to the laboratory groups whose optical constants make this kind of comparison possible, in particular S.~Zeidler, H.~Mutschke, Th.~Posch, and the Jena Laboratory Astrophysics Group, and to the maintainers of the ARIA archive at the University of Oxford and of the public compilations from which the data were retrieved.

\emph{AI and agentic systems.} This work was carried out with agentic AI systems under the author's direction. Gemini 4 Neon (Google, via Antigravity) assisted with archival queries, analysis code, figure generation, and drafting, while GPT-6.3 Astra (OpenAI, via Codex) served as an independent adversarial reviewer across multiple audit rounds. Agreement between AI systems is not independent scientific confirmation. All computations ran on the author's computer from public data. The author directed the study, reviewed the results and manuscript, and takes full responsibility for the entire work; AI systems are not authors.

\facilities{JWST (MIRI), Gaia}

\software{Python, NumPy \citep{Harris2020}, SciPy \citep{Virtanen2020}, Astropy \citep{Astropy2013,Astropy2018,Astropy2022}, Matplotlib \citep{Hunter2007}, scikit-learn \citep{Pedregosa2011}}

\appendix

\section{The Two-Transit Spectrum}

Table~\ref{tab:spectrum} lists the core spectra of the two transits, the joint spectrum with its internal uncertainty, and the preferred two-size model of Section~\ref{sec:ranking}. The internal uncertainty of a single transit is $\sqrt{2}$ times that of the joint spectrum. The full covariance matrices, the spectra of all nine reductions, the controls, and the phase-resolved spectra are in the archived results file.

\begin{table*}
\centering
\caption{Transit depths in 29 channels from the primary reduction (ppm)} \label{tab:spectrum}
\footnotesize
\begin{tabular}{crrrrrr}
\toprule
Channel (\micron) & T1 & T2 & Joint & $\sigma_{\rm joint}$ & Model & Residual \\
\midrule
5.00--5.25 & 4182.4 & 3459.9 & 3821.2 & 63.2 & 3898.2 & $-77.0$ \\
5.25--5.50 & 4144.6 & 3256.3 & 3700.5 & 80.2 & 3646.9 & $+53.6$ \\
5.50--5.75 & 3745.4 & 2985.4 & 3365.4 & 110.6 & 3409.3 & $-43.9$ \\
5.75--6.00 & 3522.3 & 2958.4 & 3240.4 & 71.6 & 3158.0 & $+82.3$ \\
6.00--6.25 & 2860.7 & 2525.0 & 2692.8 & 82.7 & 2921.8 & $-228.9$ \\
6.25--6.50 & 3208.3 & 2525.0 & 2866.6 & 61.8 & 2741.1 & $+125.6$ \\
6.50--6.75 & 3023.9 & 2375.9 & 2699.9 & 67.8 & 2552.6 & $+147.3$ \\
6.75--7.00 & 2778.6 & 2433.1 & 2605.9 & 71.8 & 2377.2 & $+228.6$ \\
7.00--7.25 & 2334.5 & 2041.8 & 2188.2 & 54.8 & 2236.2 & $-48.0$ \\
7.25--7.50 & 2530.9 & 1836.5 & 2183.7 & 60.5 & 2078.4 & $+105.3$ \\
7.50--7.75 & 2235.1 & 1618.6 & 1926.8 & 51.9 & 1942.0 & $-15.2$ \\
7.75--8.00 & 2094.7 & 1756.5 & 1925.6 & 41.3 & 1827.0 & $+98.7$ \\
8.00--8.25 & 1834.0 & 1393.8 & 1613.9 & 56.9 & 1699.1 & $-85.2$ \\
8.25--8.50 & 1521.8 & 1521.7 & 1521.8 & 37.4 & 1586.9 & $-65.2$ \\
8.50--8.75 & 1707.3 & 1558.1 & 1632.7 & 62.7 & 1410.8 & $+221.9$ \\
8.75--9.00 & 1749.2 & 1077.7 & 1413.4 & 56.9 & 1269.3 & $+144.2$ \\
9.00--9.25 & 1575.1 & 908.5 & 1241.8 & 59.6 & 1337.2 & $-95.4$ \\
9.25--9.50 & 1347.8 & 1034.5 & 1191.2 & 53.4 & 1648.4 & $-457.2$ \\
9.50--9.75 & 2222.3 & 1759.1 & 1990.7 & 72.6 & 1837.3 & $+153.5$ \\
9.75--10.00 & 3463.5 & 3068.1 & 3265.8 & 86.7 & 2833.2 & $+432.6$ \\
10.00--10.25 & 4406.0 & 3395.0 & 3900.5 & 103.8 & 3848.3 & $+52.1$ \\
10.25--10.50 & 4256.1 & 3336.2 & 3796.2 & 97.1 & 3906.9 & $-110.8$ \\
10.50--10.75 & 4264.8 & 4043.7 & 4154.3 & 108.2 & 4163.7 & $-9.4$ \\
10.75--11.00 & 4788.5 & 4199.3 & 4493.9 & 140.1 & 4741.6 & $-247.7$ \\
11.00--11.25 & 6168.5 & 5137.3 & 5652.9 & 103.7 & 5662.8 & $-9.9$ \\
11.25--11.50 & 5797.0 & 5410.0 & 5603.5 & 145.7 & 5744.8 & $-141.3$ \\
11.50--11.75 & 6096.4 & 4157.7 & 5127.0 & 142.9 & 5119.9 & $+7.2$ \\
11.75--12.30 & 4847.3 & 2887.6 & 3867.5 & 202.1 & 4506.7 & $-639.3$ \\
12.30--12.65 & 3848.9 & 2761.7 & 3305.3 & 363.0 & 3552.9 & $-247.6$ \\
\bottomrule
\end{tabular}
\par\vspace{4pt}
\parbox{0.8\textwidth}{\footnotesize \textsc{Note}---T1 is the mean of segments 4 and 5 and T2 the mean of segments 37 and 38. $\sigma_{\rm joint}$ is the internal scatter of the joint depth. The model is the best two-size fit of San Carlos olivine at 551~K with $\fmax=0.8$, and the residual is the joint depth minus the model.}
\end{table*}

\bibliographystyle{aasjournal}
\bibliography{refs}

\end{document}